\documentclass[preprint,12pt]{elsarticle}

\usepackage{xcolor} %
\usepackage{subcaption}   %

\usepackage{amssymb}

\usepackage{amsmath}

\usepackage{tabularx} %

\usepackage[section]{placeins}
\usepackage{caption}
\usepackage{graphicx}
\usepackage{booktabs}
\usepackage{siunitx} %
\usepackage{makecell}
\usepackage{bm}
\usepackage{amsmath}

\usepackage[hidelinks]{hyperref}

\journal{Energy}

\begin{document}

\begin{frontmatter}

\title{Hierarchical Bayesian Calibration of a Thermal-Hydraulic System Model Using Multiple Transients: Application to NACIE-UP}

\author[uw]{Zikang Yao\corref{cor1}}
\author[uw]{Eugene Yee}
\author[uw]{Fue-Sang Lien}

\cortext[cor1]{Corresponding author. Email: z24yao@uwaterloo.ca}

\affiliation[uw]{
    organization={Department of Mechanical and Mechatronics Engineering, University of Waterloo},
    addressline={200 University Avenue West},
    city={Waterloo},
    postcode={N2L 3G1},
    state={Ontario},
    country={Canada}
}

\begin{abstract}
{
{
{Calibration against one thermal-hydraulic transient can constrain model parameters differently from calibration against another, with consequences for prediction under new conditions. This study examines these differences through hierarchical Bayesian calibration of a Flownex SE model of the NACIE-UP lead-bismuth eutectic loop. Resistance, thermal-capacitance, and powder-gap conductivity corrections are shared across experiments, while case-specific power biases and residual scales follow population distributions. Adaptive principal component analysis--Gaussian process regression surrogates support calibration using the gas flow transition (GFT) and power transition (PT) experiments. The protected loss-of-flow accident (PLOFA) experiment is withheld to assess prediction when gas-lift removal and power reduction occur together. Joint calibration shifts the shared corrections and separates the case-level power biases, rather than averaging the single-case parameter estimates. In PLOFA, GFT-only calibration more closely reproduces the initial mass flow, whereas PT-only calibration follows parts of the temperature response more closely. The hierarchical prediction captures the main coupled trends and accounts for variability in the new case, although it does not give the closest mean response in every channel. The comparison shows how calibration experiments constrain different aspects of a transient response and how sharing physical corrections changes the allocation of mismatch to case-specific parameters. These distinctions are relevant when using calibrated system models to predict transients outside the calibration set.}
\par}
\par}
\end{abstract}


\end{frontmatter}

\section{Introduction}

{Thermal-hydraulic system models support the assessment of nuclear energy systems under operating and accident conditions that cannot all be reproduced experimentally. Their use therefore requires an assessment of both predictive accuracy and uncertainty. Inverse uncertainty quantification (IUQ) uses experimental observations to infer uncertain model inputs, providing distributions that can be propagated through subsequent simulations~\cite{kennedy2001calibration,wu2021survey}. Calibration alone, however, does not establish that these distributions remain appropriate under a different transient. Validation must assess predictive errors under conditions beyond those used to fit the model~\cite{bayarri2007validation}. For predictions outside the calibration set, the relevant question is whether the inferred corrections describe the system response across changes in operating conditions, rather than only reproducing the experiment used for inference.}

{The information available for calibration depends on how an experiment perturbs the system and which responses are measured. The SAPIUM framework places the selection and assessment of experimental evidence within a systematic process for quantifying thermal-hydraulic model input uncertainty~\cite{baccou2020sapium}. Wu et al.~\cite{wu2019identifiability} demonstrated the connection between parameter sensitivity and identifiability in nuclear thermal-hydraulic IUQ: a parameter cannot be well constrained by responses that carry little information about it. In a circulation loop, changes in driving force and heater power can provide different constraints on hydraulic resistance, heat storage, and heat transfer. These effects are coupled, allowing different parameter combinations to produce similar measured responses. Uncertain experimental inputs and model inadequacy further complicate the interpretation of fitted parameters; Rumsey et al.~\cite{rumsey2020nuisance} showed how measurement uncertainties treated as nuisance inputs can be overfitted during Bayesian calibration. Modular Bayesian methods have addressed these issues by treating parameter uncertainty and model discrepancy separately~\cite{wu2018theory}. Their application to TRACE with BFBT void-fraction data also illustrates the importance of allocating experimental data between calibration and validation~\cite{wu2018trace}. A correction inferred from one transient may consequently absorb effects specific to that experiment, which need not persist when the boundary conditions change.}

{Combining experiments can provide complementary information, but also requires a choice about which parameters should be shared. Separate calibrations allow each dataset to select its own corrections, whereas a joint model with all parameters shared requires the same values to describe every experiment. Hierarchical models allow an intermediate structure by linking case-specific parameters through population distributions. Nagel and Sudret~\cite{nagel2016multilevel} formulated multilevel inverse problems in this way, allowing related experiments to inform one another while retaining variation in their inputs. This approach has already been applied to nuclear thermal-hydraulic calibration. Perret et al.~\cite{perret2024hierarchical} used hierarchical Bayesian calibration for TRACE choked-flow data from two separate-effect test facilities, accommodating differences between facilities and validating the inferred uncertainty on similar experiments. Xie et al.~\cite{xie2025critical} grouped critical-flow observations by test conditions and geometry, allowing calibration parameters to vary between groups. Their comparisons showed improved agreement after propagating the hierarchical IUQ results. These studies demonstrate the value of representing experimental differences explicitly when combining calibration data.}

{Hierarchical IUQ has also been applied to transient data. Wang~\cite{wang2024timedependent} combined hierarchical modeling with surrogate representations for the PSBT benchmark and assessed predictions using transients withheld from calibration. Building on these studies, the present work examines how shared physical corrections and experiment-specific adjustments affect prediction in an integral liquid-metal loop. In the proposed calibration structure, resistance, thermal-capacitance, and conductivity corrections are shared, while power biases and residual scales vary between experiments. Sharing the physical corrections requires them to describe both calibration transients, while the population distributions provide case-level values for a new transient. The issue to be assessed is how this division changes the inferred parameters and the coupled flow and temperature predictions, including situations in which the separate calibrations perform differently across output channels.}

{This assessment requires repeated transient calculations for each experiment included in the likelihood. Gaussian process surrogates can reduce the cost of these evaluations~\cite{refGP_tutorial}, while output reduction and sequential training designs help manage high-dimensional responses and limited simulation budgets~\cite{refSurrogateTricks}. Basis representations offer a practical way to handle such responses: Higdon et al.~\cite{higdon2008output} used dimension reduction within Bayesian calibration to make inference with high-dimensional simulator outputs tractable. Sequential design addresses the input side of the problem. Li and Marzouk~\cite{li2014adaptive} constructed surrogates over distributions that progressively concentrate on the posterior, while Sinsbeck and Nowak~\cite{sinsbeck2017sequential} selected evaluations by reducing a Bayes risk associated with likelihood approximation. Here, principal component analysis (PCA) compresses the multichannel transient responses, and Gaussian process regression (GPR) predicts the retained coefficients. The adaptive procedure developed in our companion manuscript adds simulator evaluations using the current posterior, surrogate uncertainty, and candidate diversity, while retaining exploration of the prior domain. It serves as the computational basis for the present comparison; the focus here is the calibration structure and its consequences for prediction.}

{The application uses the NACIE-UP lead-bismuth eutectic loop and its benchmark transients~\cite{forgione2019posttest}. The gas flow transition (GFT) reduces the gas-lift driving force at constant heater power, whereas the power transition (PT) reduces heater power while maintaining gas injection. These experiments are used separately and jointly to calibrate the Flownex SE model. The protected loss-of-flow accident (PLOFA) combines gas-lift removal with rapid power reduction; its measurements are excluded from calibration and reserved for prediction assessment. Comparing GFT-only, PT-only, and hierarchical joint calibration reveals how the choice of experiments and parameter sharing affect the common corrections, case-level power biases, and predicted responses. The comparison examines both flow and temperature, together with their predictive intervals, to assess the transfer of calibration information to a transient that combines the hydraulic and thermal changes imposed separately in the calibration experiments.}

\section{The NACIE-UP Facility and System-Level Numerical Model Analysis}

\subsection{Overview of NACIE-UP Loop}

\begin{figure}[h]
    \centering
    \includegraphics[width=1\linewidth]{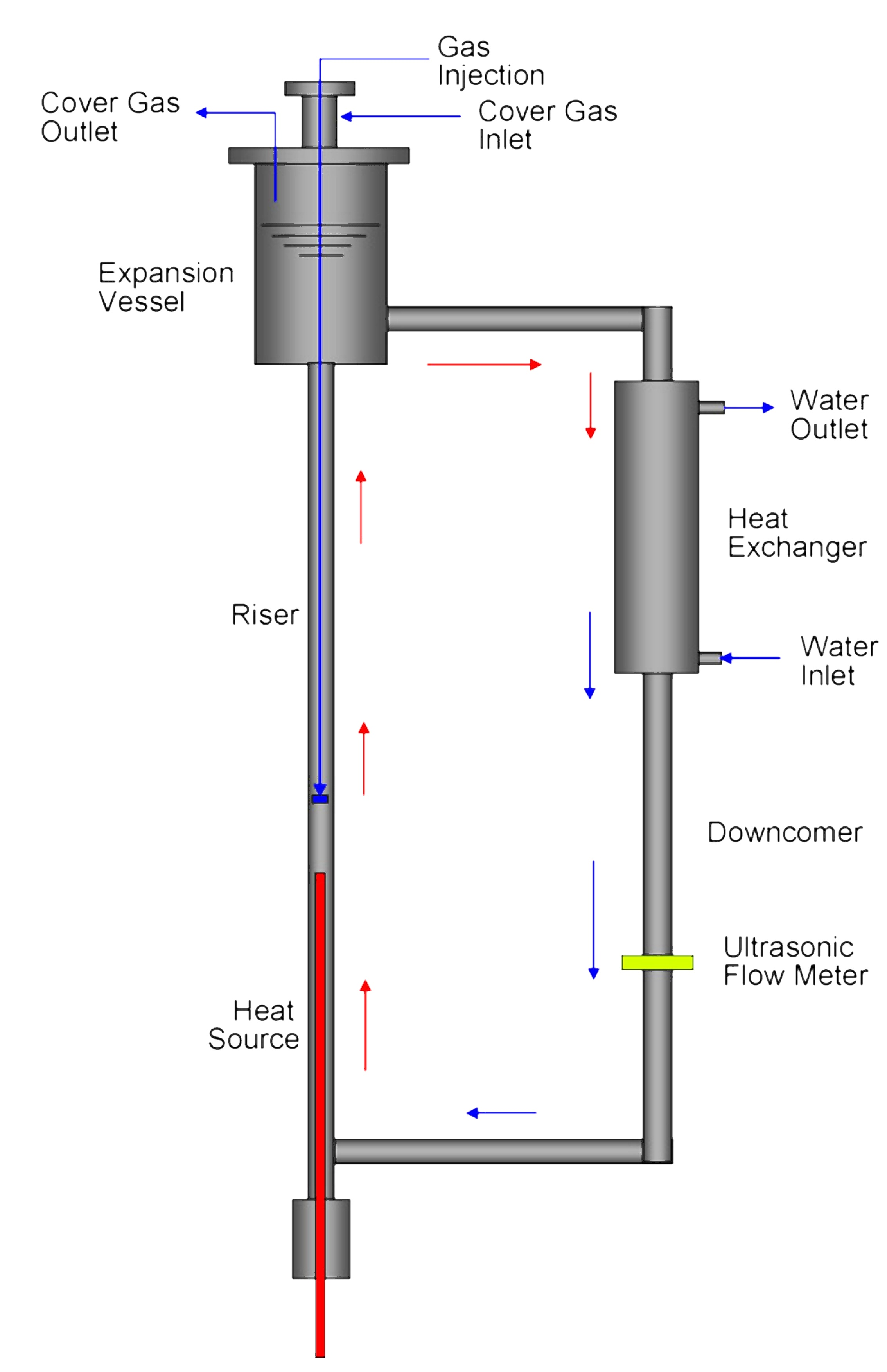}
    \caption{Layout of the NACIE loop experimental configuration\cite{forgione2019posttest}.}
    \label{fig:nacie_layout}
\end{figure}

NACIE-UP is a lead-bismuth eutectic (LBE) loop facility developed at ENEA Brasimone Research Centre for the qualification and characterization of components, systems, and operating procedures relevant to heavy liquid metal nuclear technologies \cite{forgione2019posttest}. The facility is designed to support both forced and natural circulation experiments, enabling the investigation of thermal-hydraulic behavior, flow dynamics, chemistry control, corrosion phenomena, and liquid-metal heat exchange under representative operating conditions. As shown in  Fig.~\ref{fig:nacie_layout}, the loop has a rectangular layout with a total height of approximately 7.7 m and consists of two vertical legs, namely the riser and the downcomer, connected by horizontal piping sections. A prototypical fuel pin simulator (FPS) is installed in the lower part of the riser, while a heat exchanger (HX) is located in the upper part of the downcomer. The elevation difference between the FPS and HX provides the driving head required to sustain natural circulation. The primary loop is constructed from AISI 304 stainless steel and can operate with lead, LBE, or water as the working fluid depending on the experimental configuration. The FPS consists of 19 electrically heated pins arranged in a triangular lattice and separated by wire spacers. The maximum bundle power is about 235 kW, corresponding to an estimated wall heat flux of approximately 1~MW\,m$^{-2}$. The HX is a shell-and-tube bayonet-type heat exchanger designed to transfer up to 250 kW from the primary LBE loop to a pressurized water secondary circuit. It contains seven double-wall tubes arranged in a hexagonal lattice, with the secondary water system operating at about 16 bar and including a circulation pump, pre-heater, air cooler, and pressurizer. In addition, an argon injection system is installed near the top of the riser to support loop operation during transients and to facilitate gas separation from the LBE.

{
The loop couples buoyancy-driven flow, heat storage, and heat removal within the same transient. Measurements of flow and temperature at several locations therefore provide a joint test of the hydraulic and thermal model predictions.
\par}

\subsection{NACIE-UP Benchmark Test Cases}
The three transient cases are not intended to reproduce complete reactor accident sequences, but rather to isolate representative thermal-hydraulic mechanisms relevant to heavy-liquid-metal-cooled reactor systems. The GFT case represents a partial reduction of the circulation driving force, analogous to a mild flow-reduction transient. The PT case represents a power-reduction transient, where the thermal source term is decreased while the circulation enhancement remains unchanged. The PLOFA case is the most accident-relevant scenario, representing a protected loss-of-flow event in which the forced-circulation enhancement is removed and the heat source is rapidly reduced, leading the system toward a natural-circulation regime.

Three transient benchmark cases are considered to assess the dynamic response of the NACIE-UP loop under different operating conditions. In all cases, the transient is initiated at approximately \(t=60~\mathrm{min}\), driving the system from an initial steady state to a new final condition. The primary loop is filled with LBE up to the high-level sensor in the expansion tank, with argon cover gas pressurized at 1.4~bar. The main boundary-condition changes and circulation regimes of the three transient cases are summarized in Table~\ref{tab:nacieup_transient_cases}.

\begin{table}[htbp]
\centering
\caption{Summary of the NACIE-UP transient benchmark cases.}
\label{tab:nacieup_transient_cases}

\resizebox{\textwidth}{!}{%
\begin{tabular}{
    l
    l
    l
    l
    l
    l
}
\toprule
{Case}
& {Transient trigger}
& {FPS power}
& {Argon injection}
& {HX water flow rate}
& {Circulation regime} \\
\midrule
Gas Flow Transition (GFT)
& Gas-flow reduction
& 50~kW constant
& 20 to 10~Nl/min
& 10~m$^3$/h
& Forced convection \\

Power Transition (PT)
& Power reduction
& 100 to 50~kW at 1~kW/s
& 18~Nl/min constant
& 6.6~m$^3$/h
& Forced convection \\

Protected Loss of Flow Accident (PLOFA)
& Gas-lift removal and power reduction
& 100 to 10~kW at 10~kW/s
& 20 to 0~Nl/min
& 10~m$^3$/h
& Forced and natural circulation\\
\bottomrule
\end{tabular}
}
\end{table}
{
GFT and PT are used for calibration because they impose different changes in circulation driving force and heater power. PLOFA combines gas-lift removal with power reduction and is excluded from calibration. This assignment permits the inferred parameter distributions to be evaluated under a third combination of boundary conditions.
\par}

\subsection{Flownex SE model}

\begin{figure}
    \centering
    \includegraphics[width=0.75\linewidth]{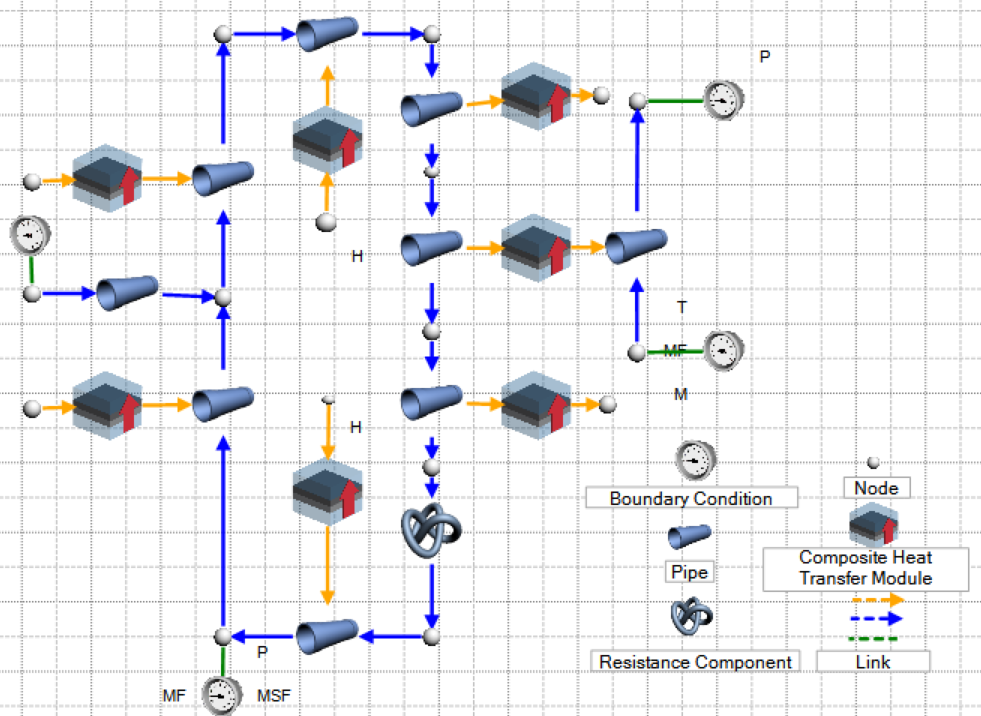}
    \caption{Nodalization (representation) used for the modeling of the NACIE-UP loop in Flownex SE.}
    \label{fig:flownex_layout}
\end{figure}

{
The NACIE-UP loop was modeled in Flownex SE~\cite{flownex2023} using the nodalization in Fig.~\ref{fig:flownex_layout}. The model includes the main pipes, junctions, branches, heater section, and heat exchanger. Heater power is applied to the fuel-pin region, and ambient heat-transfer coefficients represent heat losses through the insulation and external convection. External heating cables are represented through boundary heat-transfer conditions to maintain the LBE temperature during low-power operation.
\par}

{
Four physical inputs are calibrated: heater power bias $P_b$, resistance factor $f_R$, thermal-capacitance factor $f_C$, and powder-gap conductivity perturbation factor $f_{\lambda}$. The first two factors, $f_R$ and $f_C$, scale their reference model quantities. The conductivity parameter instead controls a temperature-dependent perturbation of the reference correlation, as defined below.
\par}

{
The power bias $P_b$ corrects the nominal heater input. It affects the loop energy balance and, through the temperature-dependent buoyancy force, the circulation rate.
\par}

{
The factor $f_R$ scales the reference hydraulic resistance, which represents frictional and local losses in the loop. It changes the pressure-loss balance and hence the predicted mass flow.
\par}

{
The factor $f_C$ scales the reference volumetric heat capacity of the outer conduction layer. The reference value is $4500~\mathrm{kJ/(m^3\cdot K)}$, assigned to stainless steel 304 in the model. This correction represents uncertainty in effective heat storage arising from material properties and the lumped representation of the wall and insulation. Its influence is assessed through the transient temperature response.
\par}

\begin{figure}
    \centering
    \includegraphics[width=0.75\linewidth]{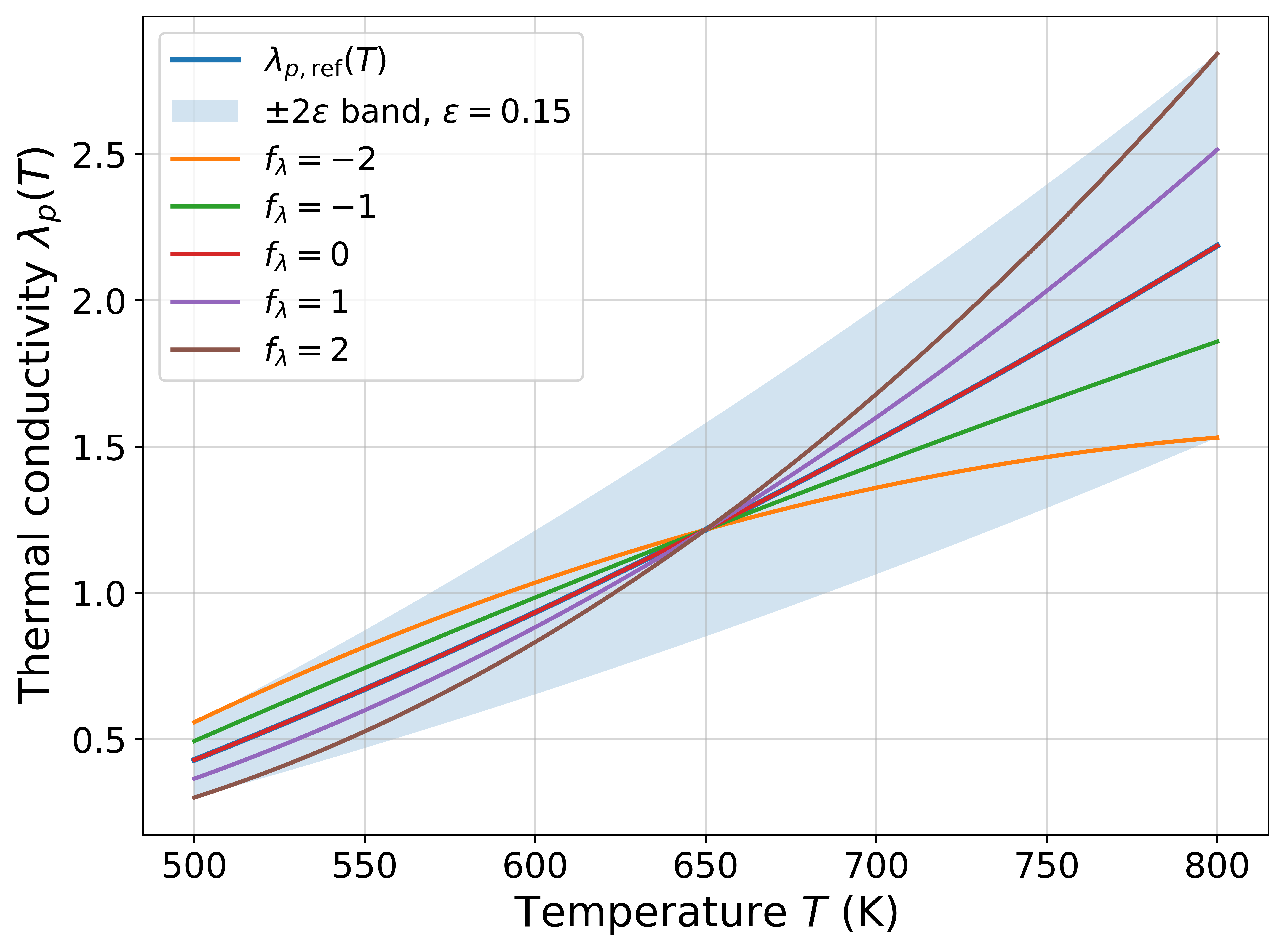}
\caption{Reference and perturbed powder-gap thermal conductivity curves over the operating temperature range.}
    \label{fig:perturbed powder-gap}
\end{figure}

The fourth parameter is the powder-gap thermal-conductivity perturbation factor, $f_{\lambda}$. The reference powder-gap thermal conductivity is taken from Rozzia et al.~\cite{rozzia2015} and expressed as

\begin{equation}
\lambda_{p,\mathrm{ref}}(T)
=
4.0794\times10^{-6}T^{2}
+
5.5745\times10^{-4}T
-
0.8694 ,
\end{equation}
where $T$ is in K and $\lambda_{p,\mathrm{ref}}$ is in W\,m$^{-1}$\,K$^{-1}$. In this study, $f_{\lambda}=0$ corresponds to this reference correlation. The perturbed conductivity is redefined as
\begin{equation}
\lambda_p(T)
=
\lambda_{p,\mathrm{ref}}(T)
\left[
1+\varepsilon f_{\lambda}\phi(T)
\right],
\end{equation}
with
\begin{equation}
\phi(T)
=
\frac{2(T-T_{\mathrm{mid}})}
     {T_{\max}-T_{\min}},
\qquad
T_{\mathrm{mid}}
=
\frac{T_{\min}+T_{\max}}{2}.
\end{equation}
{
The perturbation magnitude is $\varepsilon=0.15$, with $T_{\min}=500~\mathrm{K}$ and $T_{\max}=800~\mathrm{K}$. Since $\phi(T)$ changes sign at $T_{\mathrm{mid}}$, the correction changes the temperature dependence of conductivity: for positive $f_{\lambda}$, it decreases conductivity below the midpoint and increases it above the midpoint. Figure~\ref{fig:perturbed powder-gap} shows the resulting curves. This parameter allows the calibration to adjust the powder-gap heat-transfer response without replacing the reference correlation.
\par}

\section{Methodology}
\subsection{Calibration structure and modeling assumptions}
\begin{figure}[htbp]
    \centering

    \begin{subfigure}{\textwidth}
        \centering
        \includegraphics[width=0.95\linewidth]{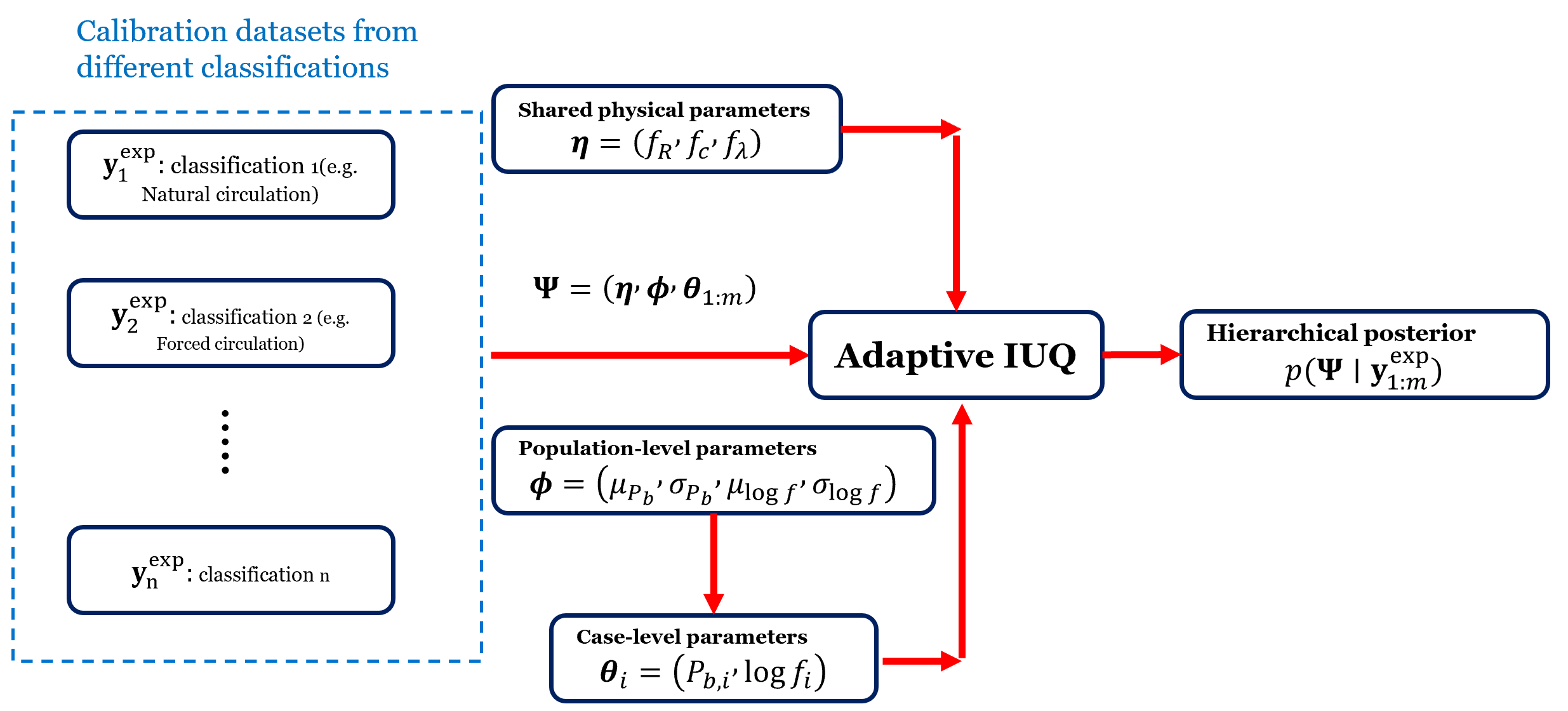}
        \caption{Hierarchical Bayesian structure for multi-case IUQ.}
        \label{fig:method_hierarchical}
    \end{subfigure}

    \vspace{0.4cm}

    \begin{subfigure}{\textwidth}
        \centering
        \includegraphics[height=0.85 \linewidth]{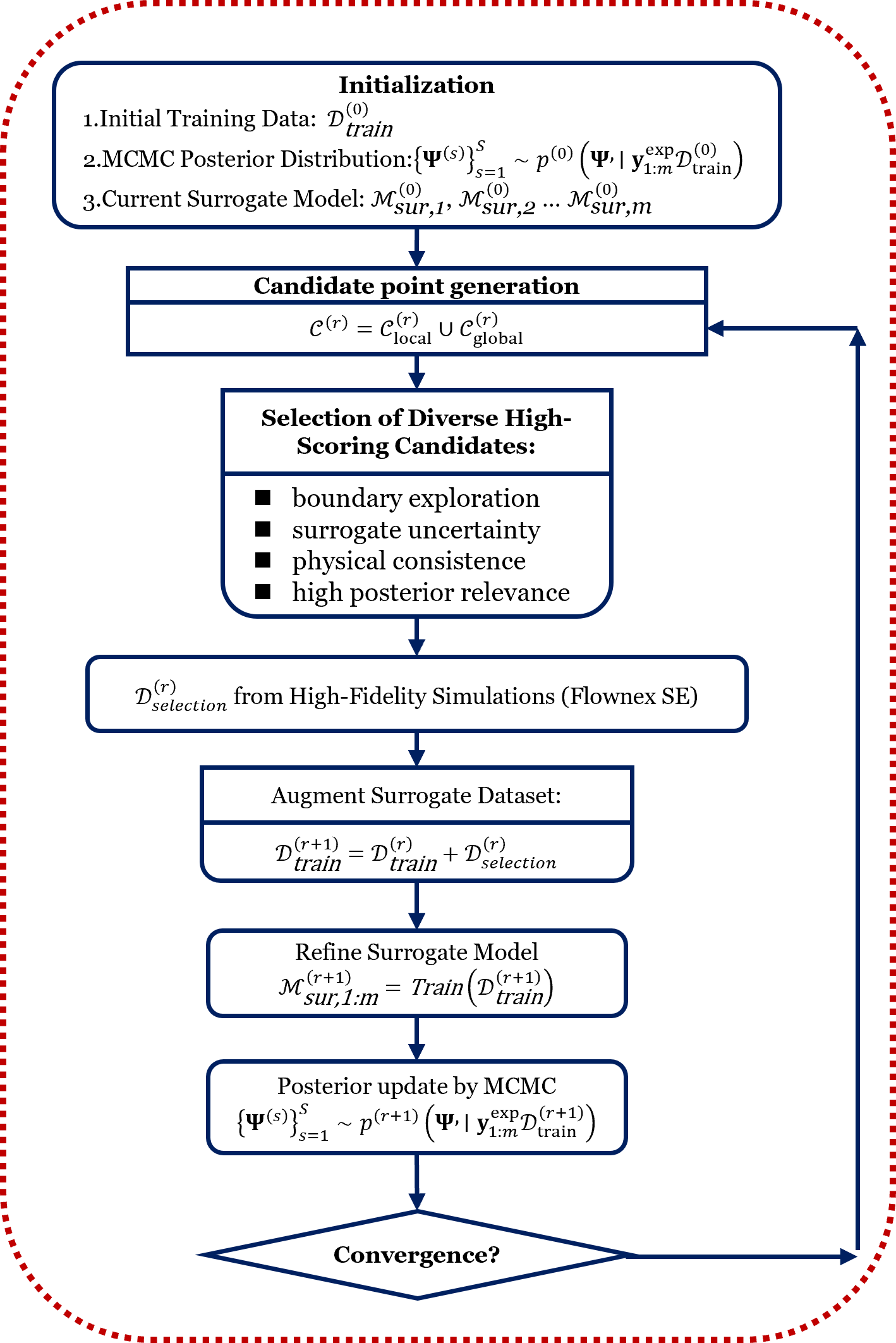}
        \caption{Posterior-guided adaptive refinement procedure.}
        \label{fig:method_adaptive}
    \end{subfigure}

    \caption{Overall framework of the proposed hierarchical adaptive IUQ method.}
    \label{fig:hierarchical_adaptive_iuq}
\end{figure}

{
Figure~\ref{fig:hierarchical_adaptive_iuq} shows the parameter structure and surrogate refinement procedure. The calibration jointly estimates common physical corrections and experiment-specific power biases and residual scales.
\par}

{
The resistance, thermal-capacitance, and conductivity corrections are shared because GFT and PT use the same facility and numerical model. Power bias varies between experiments, and a separate residual scale describes the remaining mismatch in each case. Population distributions link the case-level parameters and are used to generate their values for PLOFA prediction.
\par}

{
These parameters are effective calibration quantities. A shared correction may compensate for model simplifications, and a case-level power bias may absorb boundary-condition errors as well as heater-input uncertainty. The residual scale describes the magnitude of unexplained mismatch. Because only two experiments inform the population distributions, the inferred case-to-case variability is assessed here through prediction of one additional transient.
\par}

\subsection{Prior, Likelihood, and Posterior Formulation}
The hierarchical Bayesian formulation is constructed by combining prior information on the uncertain parameters with the likelihood of observing the experimental data. For the \(i\)-th calibration case, the experimental response vector is denoted by
\begin{equation}
\mathbf{y}^{\mathrm{exp}}_i,
\qquad i=1,\ldots,m,
\end{equation}
where \(m\) is the total number of calibration cases. The complete experimental dataset is written as
\begin{equation}
\mathbf{y}^{\mathrm{exp}}_{1:m}
=
\left\{
\mathbf{y}^{\mathrm{exp}}_1,
\mathbf{y}^{\mathrm{exp}}_2,
\ldots,
\mathbf{y}^{\mathrm{exp}}_m
\right\}.
\end{equation}
The complete unknown parameter vector is defined as
\begin{equation}
\boldsymbol{\Psi}
=
\left(
\boldsymbol{\eta},
\boldsymbol{\phi},
\boldsymbol{\theta}_{1:m}
\right),
\end{equation}
where \(\boldsymbol{\eta}\) denotes the shared physical parameters, \(\boldsymbol{\phi}\) denotes the population-level parameters, and \(\boldsymbol{\theta}_{1:m}\) denotes the set of case-level parameters.
The shared physical parameters are
\begin{equation}
\boldsymbol{\eta}
=
\left(
f_R,
f_c,
f_{\lambda}
\right),
\end{equation}
where \(f_R\) is the resistance scaling factor, \(f_c\) is the thermal-capacitance scaling factor, and \(f_{\lambda}\) is the powder-gap thermal-conductivity perturbation factor. These parameters are assumed to represent common effective model corrections across the calibration cases. The notation \(f_c\) denotes the thermal-capacitance factor introduced as \(f_C\) in the model description.
For the \(i\)-th calibration case, the case-level parameters are defined as
\begin{equation}
\boldsymbol{\theta}_i
=
\left(
P_{\mathrm{b},i},
\log f_i
\right),
\qquad i=1,\ldots,m,
\end{equation}
where \(P_{\mathrm{b},i}\) is the case-specific power bias and \(\log f_i\) is the case-specific uncertainty scale factor. The collection of all case-level parameters is
\begin{equation}
\boldsymbol{\theta}_{1:m}
=
\left\{
\boldsymbol{\theta}_1,
\boldsymbol{\theta}_2,
\ldots,
\boldsymbol{\theta}_m
\right\}.
\end{equation}
The population-level parameters are
\begin{equation}
\boldsymbol{\phi}
=
\left(
\mu_{P_{\mathrm{b}}},
\sigma_{P_{\mathrm{b}}},
\mu_{\log f},
\sigma_{\log f}
\right),
\end{equation}
where \(\mu_{P_{\mathrm{b}}}\) and \(\sigma_{P_{\mathrm{b}}}\) describe the population mean and standard deviation of the case-level power bias, and \(\mu_{\log f}\) and \(\sigma_{\log f}\) describe the population mean and standard deviation of the case-level uncertainty scale factor.

{
Table~\ref{tab:prior-ranges} gives the admissible bounds for the physical and case-level parameters. The implementation rejects samples outside these bounds during posterior sampling and adaptive candidate generation.
\par}

\begin{table}[htbp]
\centering
\caption{Admissible ranges of the physical and nuisance parameters used in the Bayesian calibration.}
\label{tab:prior-ranges}

\resizebox{\textwidth}{!}{%
\begin{tabular}{
    l
    c
    S[table-format=-2.1]
    S[table-format=1.1]
    l
}
\toprule
{Parameter}
& {Units}
& {Lower bound}
& {Upper bound}
& {Description} \\
\midrule

$P_{\mathrm{b},i}$
& kW
& -5
& 5
& Case-level power bias \\

$f_R$
& ---
& 0.5
& 1.5
& Resistance scaling factor \\

$f_c$
& ---
& 0.5
& 1.5
& Thermal-capacitance scaling factor\\

$f_{\lambda}$
& ---
& -2
& 2
& Powder-gap conductivity perturbation factor \\

$\log f_i$
& ---
& -10
& 0
& Case-level model error scale factor \\

\bottomrule
\end{tabular}
}
\end{table}
Let \(\Omega\) denote the admissible parameter domain defined by Table~\ref{tab:prior-ranges}. The prior distribution of the complete parameter vector is factorized as
\begin{equation}
p(\boldsymbol{\Psi})
=
p(\boldsymbol{\eta})
p(\boldsymbol{\phi})
\prod_{i=1}^{m}
p(\boldsymbol{\theta}_i\mid\boldsymbol{\phi})
\mathbb{I}_{\Omega}(\boldsymbol{\Psi}),
\end{equation}
where \(\mathbb{I}_{\Omega}(\boldsymbol{\Psi})\) is an indicator function that equals one if \(\boldsymbol{\Psi}\in\Omega\) and zero otherwise. Here, \(p(\boldsymbol{\eta})\) describes the prior uncertainty of the shared physical parameters, \(p(\boldsymbol{\phi})\) defines the prior uncertainty of the population-level parameters, and \(p(\boldsymbol{\theta}_i\mid\boldsymbol{\phi})\) introduces the hierarchical dependence among different calibration cases.

Specifically, the case-level power-bias parameter is assumed to follow
\begin{equation}
P_{\mathrm{b},i}
\sim
\mathcal{N}
\left(
\mu_{P_{\mathrm{b}}},
\sigma_{P_{\mathrm{b}}}^{2}
\right),
\qquad
i=1,\ldots,m,
\end{equation}
subject to the admissible bounds in Table~\ref{tab:prior-ranges}. Similarly, the case-level uncertainty scale factor is modeled as
\begin{equation}
\log f_i
\sim
\mathcal{N}
\left(
\mu_{\log f},
\sigma_{\log f}^{2}
\right),
\qquad
i=1,\ldots,m,
\end{equation}
also subject to the corresponding admissible bounds. Therefore, the population-level parameters control the mean behavior and case-to-case variability of the case-level parameters. {With only two calibration cases, the inferred population spread can be sensitive to the prior on its scale parameters, a known issue in hierarchical models with few groups~\cite{gelman2006variance}.}

At the \(r\)-th adaptive iteration, the surrogate prediction for the \(i\)-th calibration case is written as
\begin{equation}
\mathbf{y}^{\mathrm{model}}_i
=
\mathcal{M}_{\mathrm{sur},i}^{(r)}
\left(
\boldsymbol{\eta},
\boldsymbol{\theta}_i
\right),
\end{equation}
where \(\mathcal{M}_{\mathrm{sur},i}^{(r)}\) is the surrogate model for the \(i\)-th case at adaptive iteration \(r\). The residual between the experimental data and the model prediction is
\begin{equation}
\mathbf{r}_i
=
\mathbf{y}^{\mathrm{exp}}_i
-
\mathbf{y}^{\mathrm{model}}_i.
\end{equation}
Assuming that the total prediction error follows a zero-mean Gaussian distribution, the likelihood for the \(i\)-th calibration case is given by
\begin{equation}
p
\left(
\mathbf{y}^{\mathrm{exp}}_i
\mid
\boldsymbol{\eta},
\boldsymbol{\theta}_i,
\mathcal{M}_{\mathrm{sur},i}^{(r)}
\right)
=
\frac{1}
{
\sqrt{
(2\pi)^{N_i}
\left|
\boldsymbol{\Sigma}_i^{(r)}
\right|
}
}
\exp
\left[
-\frac{1}{2}
\mathbf{r}_i^{\mathrm{T}}
\left(
\boldsymbol{\Sigma}_i^{(r)}
\right)^{-1}
\mathbf{r}_i
\right],
\end{equation}
where \(N_i\) is the number of experimental observations in the \(i\)-th case, and \(\boldsymbol{\Sigma}_i^{(r)}\) is the total covariance matrix used in the likelihood.
The total covariance matrix is written as
\begin{equation}
\boldsymbol{\Sigma}_i^{(r)}
=
\boldsymbol{\Sigma}_{i,\mathrm{exp}}
+
\boldsymbol{\Sigma}_{i,\mathrm{sur}}^{(r)},
\end{equation}
where \(\boldsymbol{\Sigma}_{i,\mathrm{exp}}\) is the experimental covariance matrix. The additional covariance \(\boldsymbol{\Sigma}_{i,\mathrm{sur}}^{(r)}\) is parameterized below by the case-level relative uncertainty scale. The scale factor is defined as
\begin{equation}
f_i
=
\exp(\log f_i).
\end{equation}
For a relative uncertainty model, the diagonal entries of \(\boldsymbol{\Sigma}_{i,\mathrm{sur}}^{(r)}\) can be written as
\begin{equation}
\left[
\boldsymbol{\Sigma}_{i,\mathrm{sur}}^{(r)}
\right]_{jj}
=
\left(
f_i
\left|
y^{\mathrm{model}}_{i,j}
\right|
\right)^2
,
\qquad
j=1,\ldots,N_i,
\end{equation}
{
Here, $y^{\mathrm{model}}_{i,j}$ is the predicted response at the combined channel--time index $j$. The added variance represents a relative residual scale. Despite the subscript $\mathrm{sur}$, the displayed expression contains no separate GPR predictive-variance term.
\par}

Assuming conditional independence among the calibration cases given the model parameters, the total likelihood is obtained as
\begin{equation}
p
\left(
\mathbf{y}^{\mathrm{exp}}_{1:m}
\mid
\boldsymbol{\Psi},
\mathcal{D}_{\mathrm{train}}^{(r)}
\right)
=
\prod_{i=1}^{m}
p
\left(
\mathbf{y}^{\mathrm{exp}}_i
\mid
\boldsymbol{\eta},
\boldsymbol{\theta}_i,
\mathcal{M}_{\mathrm{sur},i}^{(r)}
\right),
\end{equation}
where \(\mathcal{D}_{\mathrm{train}}^{(r)}\) is the surrogate training dataset at adaptive iteration \(r\).

According to Bayes' theorem, the hierarchical posterior distribution at the \(r\)-th adaptive iteration is
\begin{equation}
p^{(r)}
\left(
\boldsymbol{\Psi}
\mid
\mathbf{y}^{\mathrm{exp}}_{1:m},
\mathcal{D}_{\mathrm{train}}^{(r)}
\right)
=
\frac{
p
\left(
\mathbf{y}^{\mathrm{exp}}_{1:m}
\mid
\boldsymbol{\Psi},
\mathcal{D}_{\mathrm{train}}^{(r)}
\right)
p(\boldsymbol{\Psi})
}
{
p
\left(
\mathbf{y}^{\mathrm{exp}}_{1:m}
\mid
\mathcal{D}_{\mathrm{train}}^{(r)}
\right)
}.
\end{equation}
Since the denominator is a normalization constant independent of \(\boldsymbol{\Psi}\), the posterior can be written in proportional form as
\begin{equation}
p^{(r)}
\left(
\boldsymbol{\Psi}
\mid
\mathbf{y}^{\mathrm{exp}}_{1:m},
\mathcal{D}_{\mathrm{train}}^{(r)}
\right)
\propto
p(\boldsymbol{\eta})
p(\boldsymbol{\phi})
\prod_{i=1}^{m}
p(\boldsymbol{\theta}_i\mid\boldsymbol{\phi})
p
\left(
\mathbf{y}^{\mathrm{exp}}_i
\mid
\boldsymbol{\eta},
\boldsymbol{\theta}_i,
\mathcal{M}_{\mathrm{sur},i}^{(r)}
\right)
\mathbb{I}_{\Omega}(\boldsymbol{\Psi}).
\end{equation}

\subsection{Adaptive surrogate-assisted inference and stopping criteria}

{
{PCA represents the simulated responses through a reduced set of orthogonal components~\cite{jolliffe2016pca}, and GPR maps the model inputs to their retained coefficients~\cite{rasmussen2006gp}. At each refinement iteration, these surrogates provide the responses used in the hierarchical likelihood.} Samples from the current posterior guide local candidate selection, while global candidates retain exploration of the admissible domain. Surrogate uncertainty and candidate diversity guide the selection of additional simulator inputs, as summarized in Fig.~\ref{fig:method_adaptive}. Flownex SE evaluates the selected inputs, after which the surrogates are retrained and posterior sampling is repeated.
\par}

{
The training design starts with 512 Sobol points and gains 32 points per refinement iteration. Eight iterations give 768 training points. Refinement is monitored through changes in posterior means, posterior standard deviations, and representative predicted responses. For a monitored vector $\mathbf{z}$, the relative change is
\par}
\begin{equation}
\Delta_{\mathbf{z}}^{(r)}=
\frac{\|\mathbf{z}^{(r)}-\mathbf{z}^{(r-1)}\|}
{\|\mathbf{z}^{(r-1)}\|+\epsilon},\qquad \epsilon=10^{-12}.
\end{equation}
{
For parameter means and standard deviations, the stopping indicator is the maximum change across the shared, population, case-level, and complete parameter blocks. The response indicator uses the concatenated mean responses of the calibration cases. All three tolerances are 0.05. Mean surrogate uncertainty over posterior samples is monitored separately, and a simulation or iteration limit can also terminate refinement. These indicators measure stability between surrogate updates; comparisons with additional Flownex SE runs assess response accuracy.
\par}

\subsection{Posterior prediction for the held-out transient}
For the GFT-only and PT-only IUQ results, the corresponding posterior samples are directly propagated through the PLOFA surrogate. For the hierarchical IUQ result, the shared physical parameters are sampled from the hierarchical posterior, while the PLOFA-specific case-level parameters are generated from the inferred population-level distributions. For example,

\[
P_{\mathrm{b},\mathrm{PLOFA}}^{(s)}
\sim
\mathcal{N}(\mu_{P_{\mathrm{b}}}^{(s)},(\sigma_{P_{\mathrm{b}}}^{(s)})^2),
\]
and

\[
\log f_{\mathrm{PLOFA}}^{(s)}
\sim
\mathcal{N}(\mu_{\log f}^{(s)},(\sigma_{\log f}^{(s)})^2).
\]
{
For each predictive draw, the shared parameters and population parameters are taken from the same joint posterior sample. New PLOFA case-level values are then drawn conditionally on those population parameters. This procedure assumes that the case-level population model fitted to GFT and PT also applies to PLOFA.
\par}

After the PLOFA surrogate model is constructed, the posterior samples obtained from IUQ are propagated through the surrogate to obtain the posterior predictive responses. For each posterior sample \(s\), the deterministic PLOFA response is evaluated as

\[
\mathbf{y}_{\mathrm{PLOFA}}^{(s)}
=
\mathcal{M}_{\mathrm{PLOFA}}
\left(
\boldsymbol{\eta}^{(s)},
P_{\mathrm{b},\mathrm{PLOFA}}^{(s)}
\right),
\qquad s=1,\ldots,S .
\]
Here, \(\boldsymbol{\eta}^{(s)}\) denotes the sampled shared physical parameters. For the single-case IUQ results, \(P_{\mathrm{b},\mathrm{PLOFA}}^{(s)}\) is taken directly from the corresponding single-case posterior. For the hierarchical IUQ result, it is generated from the inferred population-level distribution.
To account for the case-level uncertainty scale, the predictive samples are written as

\[
\tilde{y}_{\mathrm{PLOFA},j}^{(s)}
=
y_{\mathrm{PLOFA},j}^{(s)}
+
\epsilon_j^{(s)},
\]
where \(j\) denotes the combined time-output index, and

\[
\epsilon_j^{(s)}
\sim
\mathcal{N}
\left(
0,
\left[
\exp
\left(
\log f_{\mathrm{PLOFA}}^{(s)}
\right)
\left|
y_{\mathrm{PLOFA},j}^{(s)}
\right|
\right]^2
\right).
\]
The 90\% posterior predictive interval is then obtained pointwise from the empirical quantiles of the predictive samples. Specifically, the lower and upper bounds are defined as

\[
y_{5\%,j}
=
Q_{0.05}
\left(
\left\{
\tilde{y}_{\mathrm{PLOFA},j}^{(s)}
\right\}_{s=1}^{S}
\right),
\qquad
y_{95\%,j}
=
Q_{0.95}
\left(
\left\{
\tilde{y}_{\mathrm{PLOFA},j}^{(s)}
\right\}_{s=1}^{S}
\right).
\]
{
The shaded bands are pointwise 5th--95th percentile intervals of the predictive samples. Under the formulation above, they include parameter uncertainty and the sampled relative residual term. The complete transient response is not assumed to follow a Gaussian distribution.
\par}

\section{Results }

\subsection{Adaptive surrogate convergence and validation}

{
The adaptive procedure was evaluated by its stopping behavior and by independent comparisons with Flownex SE in the posterior-relevant region. Starting from a 512-sample Sobol design within the bounds in Table~\ref{tab:prior-ranges}, the training set was enriched with 32 samples per iteration. The prescribed stopping criteria were reached after eight refinement iterations, giving a final training set of 768 samples.
\par}

{
The final surrogate was assessed at 20 additional parameter points drawn from the posterior-relevant region and excluded from training. At each point, predictions were compared with Flownex SE over the retained time points and output channels, separately for GFT and PT.
\par}

\begin{figure}[htbp]
    \centering
    \includegraphics[width=0.75\linewidth]{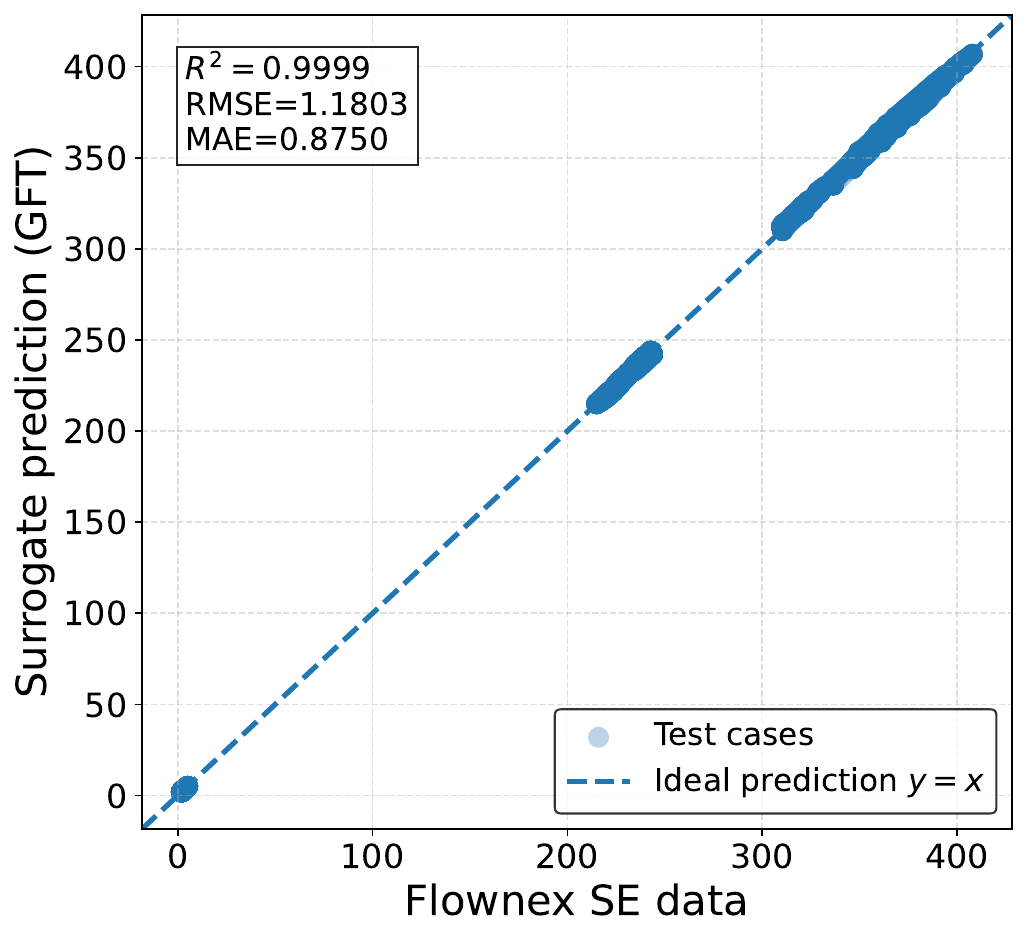}
    \caption{Comparison between surrogate predictions and Flownex SE simulations for the GFT validation samples.}
    \label{fig:surrogate_validation_GFT}
\end{figure}

\begin{figure}[htbp]
    \centering
    \includegraphics[width=0.75\linewidth]{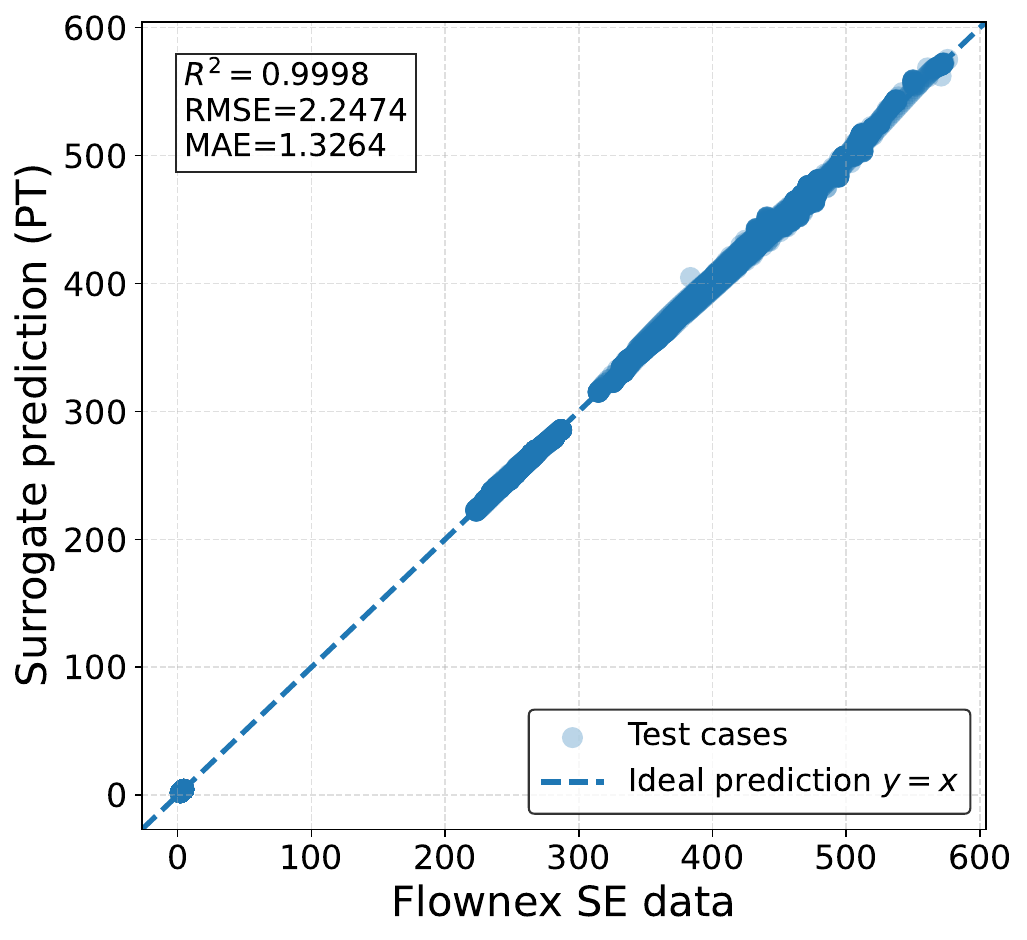}
        \caption{Comparison between surrogate predictions and Flownex SE simulations for the PT validation samples.}
    \label{fig:surrogate_validation_PT}
\end{figure}

{
{
{Figures~\ref{fig:surrogate_validation_GFT} and~\ref{fig:surrogate_validation_PT} compare the surrogate predictions with Flownex SE at the additional validation points. The agreement across the retained times and channels supports the use of the surrogate to represent both calibration transients in the tested parameter region. This check is relevant to the joint likelihood, which combines responses from GFT and PT: approximation errors in either case could affect the balance of information supplied by the two experiments. The following comparison examines the parameter distributions inferred from each experiment separately and from the joint calibration.}
\par}
\par}

{

\par}

\FloatBarrier  %
\subsection{Posterior distribution of calibrated parameters}

\begin{figure}[htbp]
\centering

\begin{subfigure}[t]{0.48\textwidth}
    \centering
    \includegraphics[width=\linewidth]{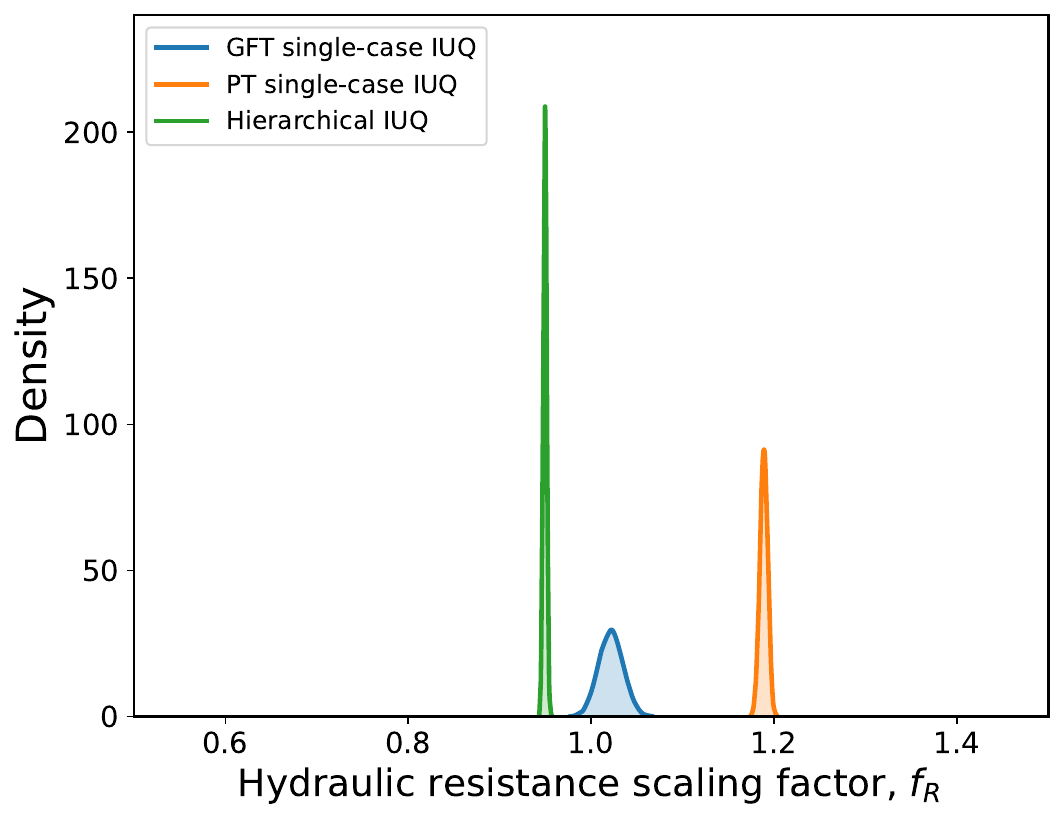}
    \caption{$f_R$}
    \label{fig:posterior_resistance}
\end{subfigure}
\hfill
\begin{subfigure}[t]{0.48\textwidth}
    \centering
    \includegraphics[width=\linewidth]{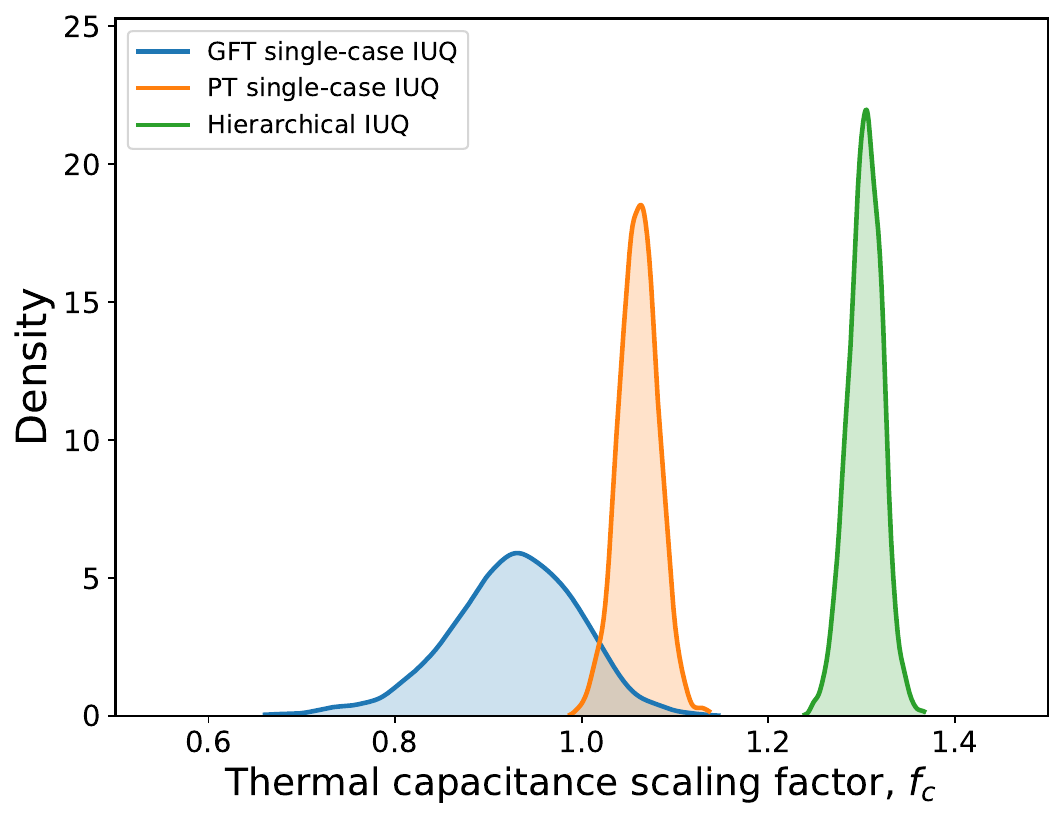}
    \caption{$f_c$}
    \label{fig:posterior_capacitance}
\end{subfigure}

\vspace{0.3cm}

\begin{subfigure}[t]{0.48\textwidth}
    \centering
    \includegraphics[width=\linewidth]{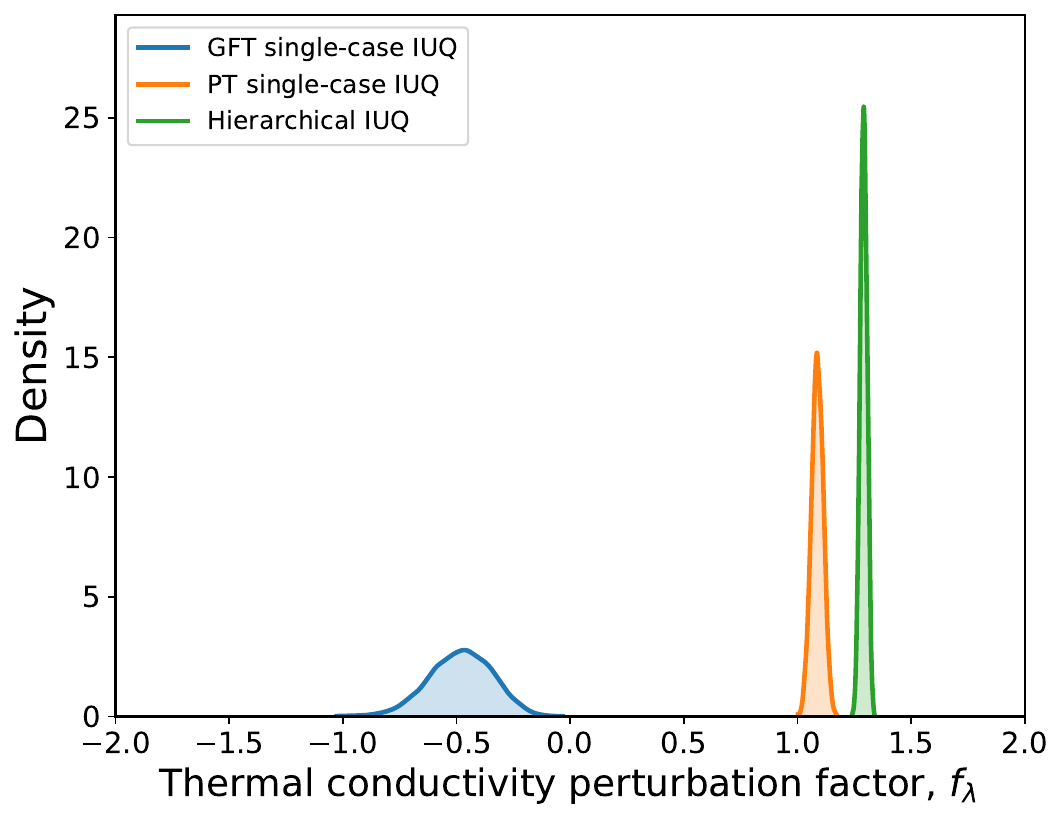}
    \caption{$f_{\lambda}$}
    \label{fig:posterior_conductivity}
\end{subfigure}
\hfill
\begin{subfigure}[t]{0.48\textwidth}
    \centering
    \includegraphics[width=\linewidth]{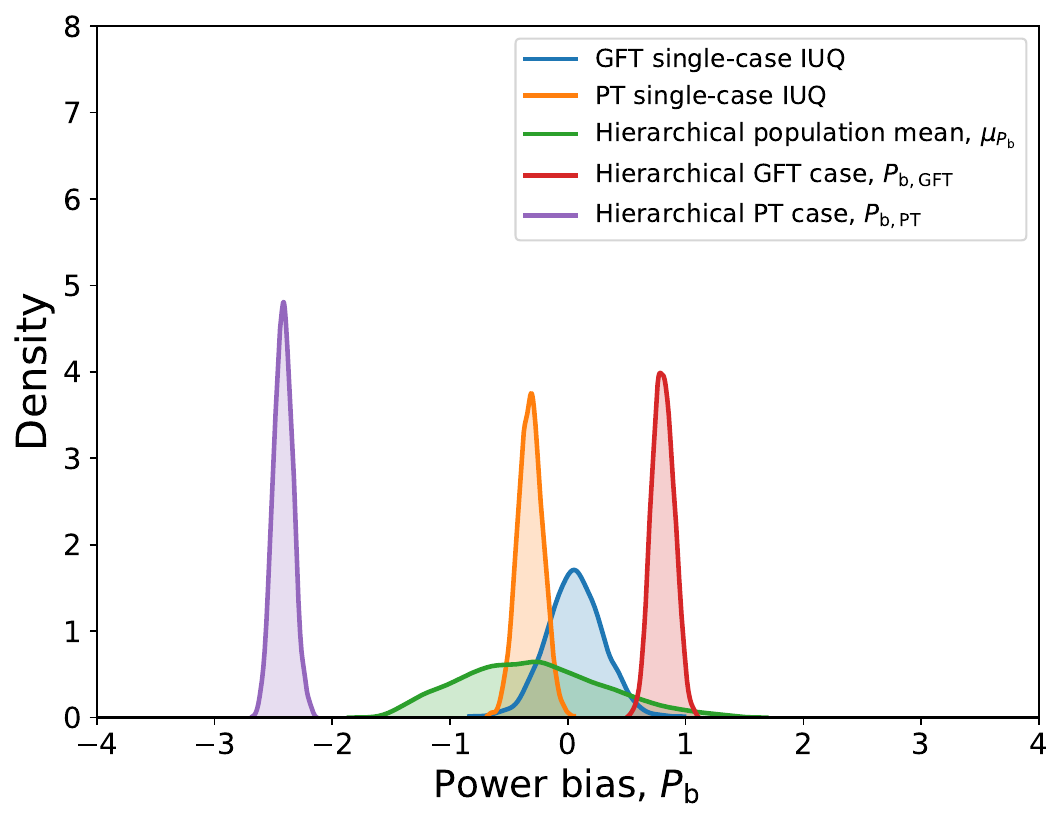}
    \caption{$P_b$}
    \label{fig:posterior_power_bias}
\end{subfigure}

\caption{Posterior marginal density distributions of the calibrated parameters obtained from GFT single-case IUQ, PT single-case IUQ, and hierarchical IUQ: (a) resistance scaling factor \(f_R\), (b) thermal capacitance factor \(f_c\), (c) thermal conductivity factor \(f_{\lambda}\), and (d) power bias \(P_b\).}
\label{fig:posterior_density}
\end{figure}

{
{
Figure~\ref{fig:posterior_density} compares the parameter marginals from GFT-only, PT-only, and hierarchical joint calibration. The single-case results differ in both location and spread, showing that the inferred corrections depend on which transient is fitted.
\par}
\par}

{
{
{The resistance posteriors have different centers for GFT and PT, and the hierarchical result is narrower and shifted relative to both. This difference is consistent with the distinct ways in which the experiments perturb circulation. GFT changes the gas-lift driving force at constant heater power, whereas PT changes the thermal input while maintaining gas injection. The resistance correction is therefore inferred alongside different changes in the loop temperature distribution and buoyancy head. Joint calibration requires a common resistance factor to describe both responses, rather than allowing each experiment to select its own correction.}
\par}

{
{The thermal-capacitance factor $f_c$ is weakly constrained by GFT and more localized under PT. The imposed power reduction in PT directly changes the loop energy balance, making the ensuing temperature response informative about effective heat storage. The hierarchical posterior lies above both single-case centers, showing that the joint fit is not an average of the separate estimates. A larger effective thermal capacitance changes the rate of temperature adjustment, while the case-level power biases alter the heat input. Their coupled adjustment offers a possible explanation for the shift, although the marginal distributions alone do not establish which compensation dominates.}
\par}
\par}

{
{
{GFT favors lower values of the conductivity perturbation factor $f_{\lambda}$ than PT, while the hierarchical posterior lies closer to the PT result. This correction affects heat removal through the powder gap and hence the temperature of the coolant returning from the heat exchanger. Its effect varies with temperature: a negative $f_{\lambda}$ raises conductivity below $T_{\mathrm{mid}}$ and lowers it above the midpoint. The different posteriors therefore represent different adjustments to the temperature dependence of heat transfer. Their interpretation must account for the temperature ranges traversed by each transient, rather than treating $f_{\lambda}$ as a uniform conductivity multiplier.}
\par}
\par}

{
{
{The power-bias distributions overlap in the single-case calibrations but separate in the hierarchical fit: the GFT bias lies closer to zero, while the PT bias has a larger magnitude. In a separate calibration, resistance, heat storage, conductivity, and power bias can adjust together to reproduce one transient. Requiring the first three corrections to be shared removes some of that freedom, and the joint fit assigns different power corrections to the two experiments. This separation shows how the inferred allocation of model mismatch changes under the shared-parameter constraint. The biases remain effective input corrections, however, and cannot be attributed uniquely to heater measurement errors.}
\par}
\par}

{
{
{These posterior changes matter because the shared corrections are carried into PLOFA prediction, while a new power bias is drawn from the inferred population distribution. The next comparison therefore tests the predictive consequences of fitting the experiments jointly, beyond their effect on individual parameter marginals. The comparison concerns the complete calibration schemes: adding the PT or GFT dataset and introducing the hierarchical structure occur together.}
\par}
\par}

\subsection{Validation on the PLOFA Transient}

{
{
{PLOFA combines gas-lift removal with rapid heater-power reduction, bringing together the changes imposed separately in GFT and PT. The loss of gas lift produces a rapid flow reduction, while the reduced heat input and stored thermal energy govern the subsequent cooling. As buoyancy-driven circulation develops, flow and heat removal remain coupled through the loop temperature distribution. Prediction of this transient therefore tests whether the corrections inferred from GFT and PT can describe both the hydraulic transition and the slower thermal response under a new combination of boundary conditions.}
\par}
\par}

{
A separate PCA--GPR surrogate is constructed for PLOFA using Flownex SE responses at inputs drawn from the hierarchical posterior-informed region. PLOFA measurements are excluded from calibration. The surrogate training design therefore uses simulator responses for the validation conditions without fitting the held-out experimental observations.
\par}

\begin{figure}[htbp]
\centering
\includegraphics[width=0.95\linewidth]{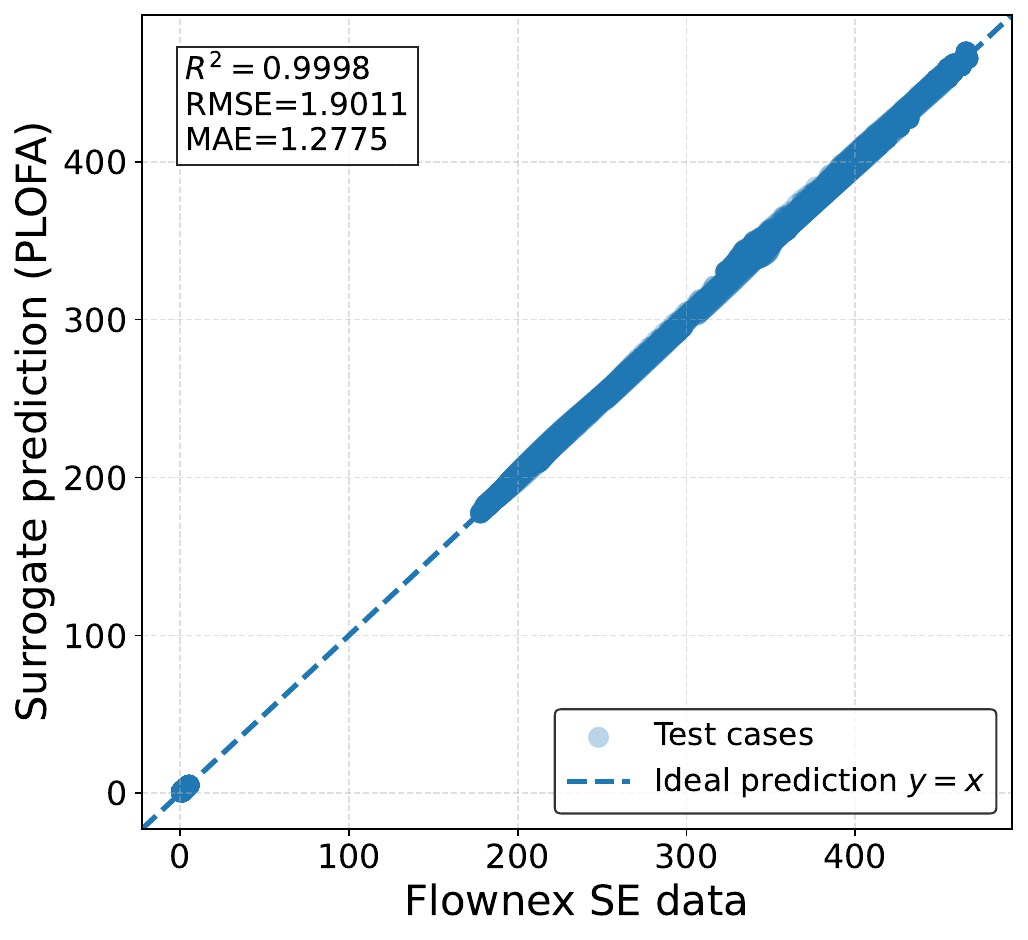}
\caption{Validation of the PLOFA surrogate model.}
\label{fig:plofa_surrogate}
\end{figure}

A total of 512 Flownex SE simulations are performed to construct the PLOFA training dataset,

\[
\mathcal{D}_{\mathrm{PLOFA}}
=
\{ \boldsymbol{\xi}_{\mathrm{PLOFA}}^{(j)}, 
\mathbf{y}_{\mathrm{PLOFA}}^{(j)} \}_{j=1}^{512},
\]
where \(\boldsymbol{\xi}_{\mathrm{PLOFA}}^{(j)}\) is the input parameter vector of the \(j\)-th simulation, and \(\mathbf{y}_{\mathrm{PLOFA}}^{(j)}\) is the corresponding Flownex SE transient response. The input vector includes the shared physical parameters and the power-bias parameter required by the PLOFA model. The trained PLOFA surrogate is denoted as

\[
\mathcal{M}_{\mathrm{PLOFA}} = \mathrm{Train}(\mathcal{D}_{\mathrm{PLOFA}}).
\]
{
{
Figure~\ref{fig:plofa_surrogate} compares the PLOFA surrogate with Flownex SE in the tested parameter region. The reconstructed responses follow the simulator trajectories. Because the design is informed by the hierarchical posterior, its accuracy over the GFT-only and PT-only propagated regions also matters for the comparison of calibration schemes.
\par}
\par}

\begin{figure}[htbp]
\centering

\begin{subfigure}{0.48\textwidth}
    \centering
    \includegraphics[width=\linewidth]{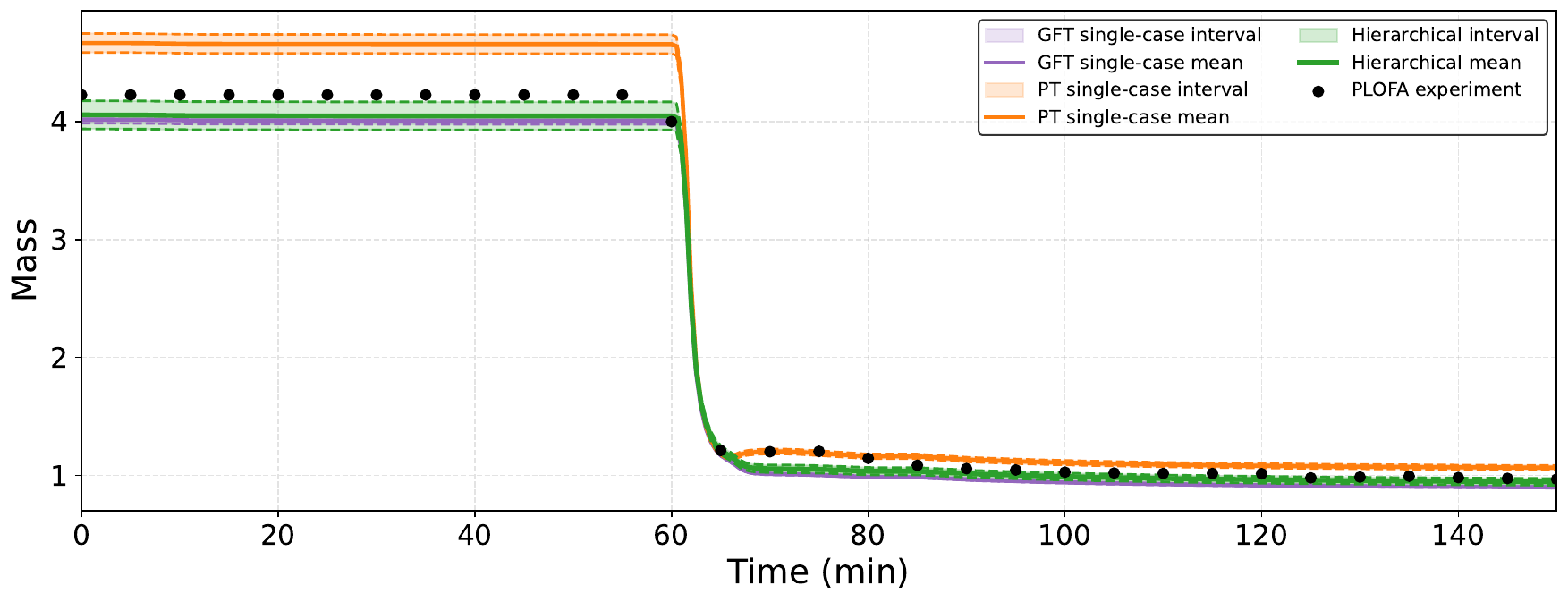}
    \caption{Mass flow rate}
    \label{fig:plofa_mass}
\end{subfigure}
\hfill
\begin{subfigure}{0.48\textwidth}
    \centering
    \includegraphics[width=\linewidth]{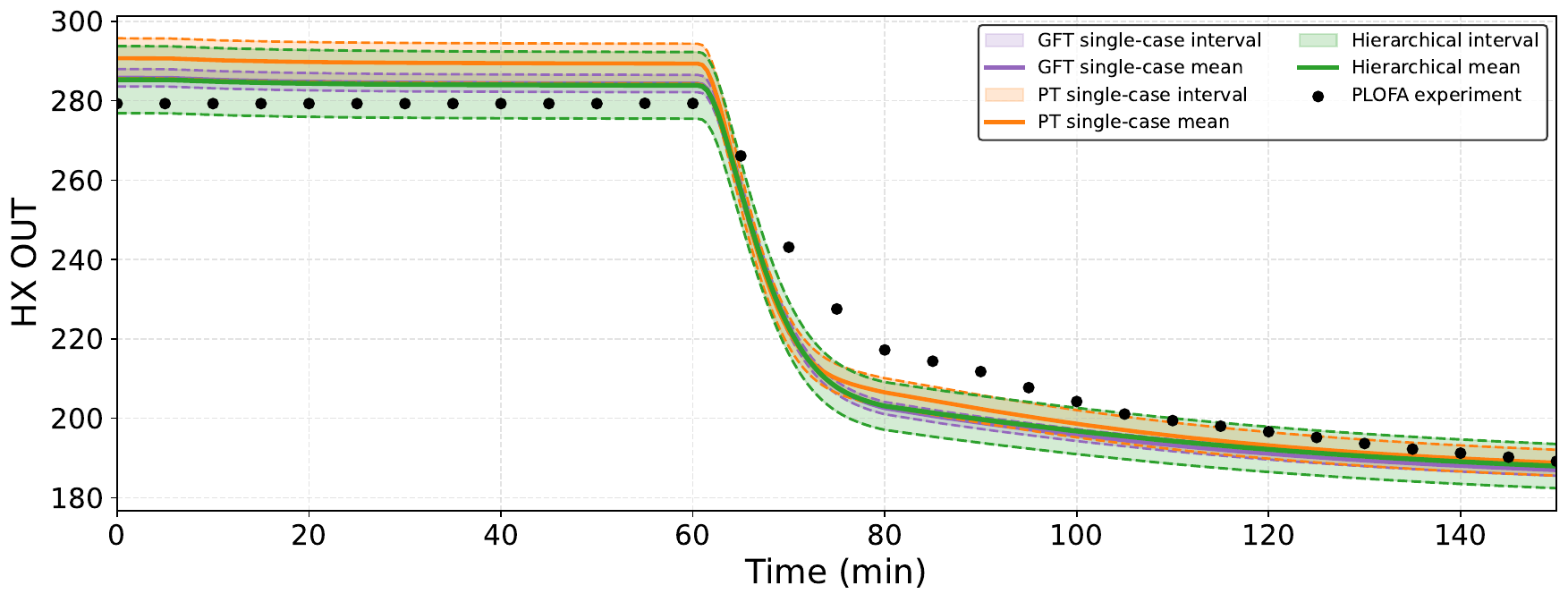}
    \caption{HX outlet temperature}
    \label{fig:plofa_hx_out}
\end{subfigure}

\vspace{0.3cm}

\begin{subfigure}{0.48\textwidth}
    \centering
    \includegraphics[width=\linewidth]{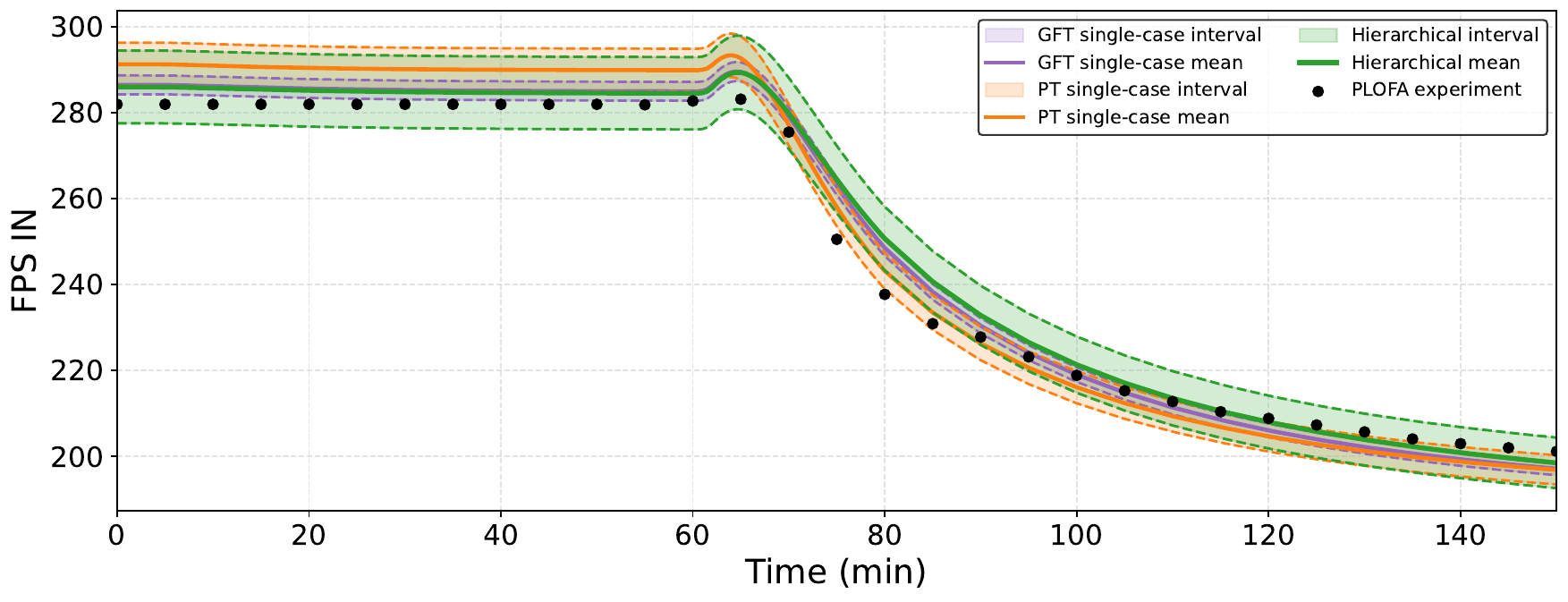}
    \caption{FPS inlet temperature}
    \label{fig:plofa_fps_in}
\end{subfigure}
\hfill
\begin{subfigure}{0.48\textwidth}
    \centering
    \includegraphics[width=\linewidth]{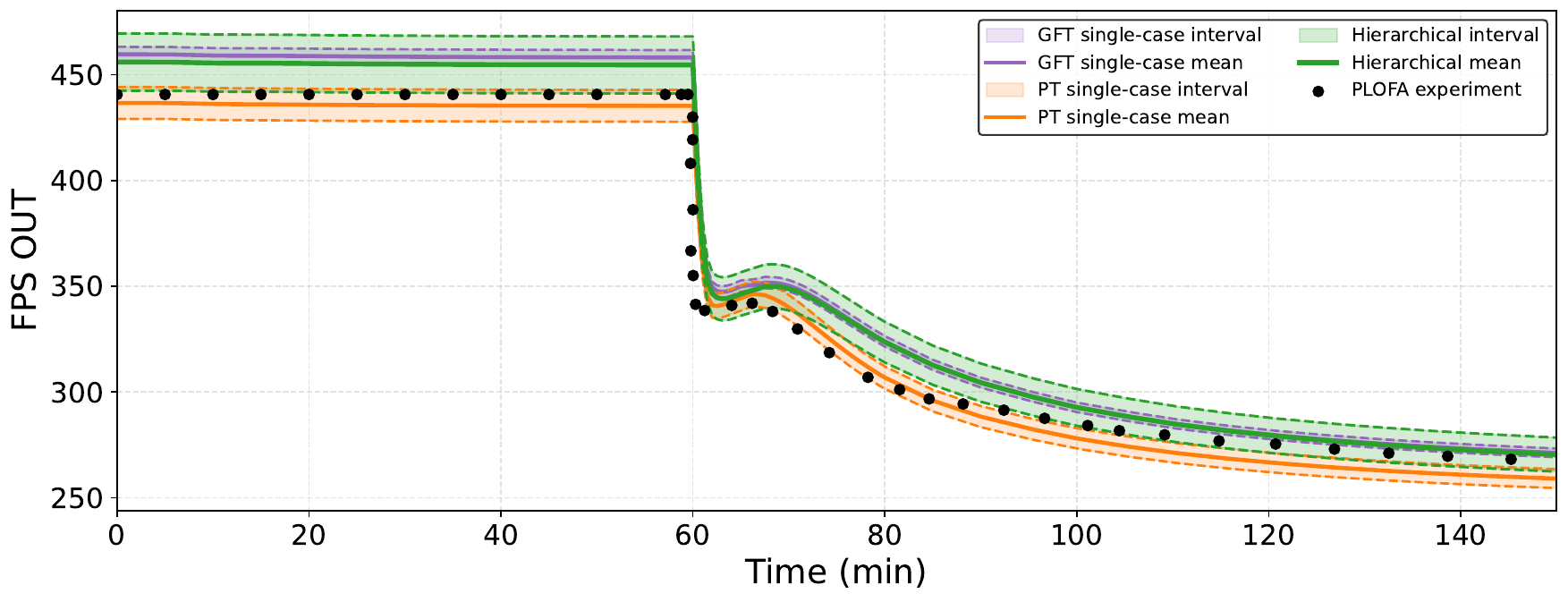}
    \caption{FPS outlet temperature}
    \label{fig:plofa_fps_out}
\end{subfigure}

\vspace{0.3cm}

\begin{subfigure}{0.48\textwidth}
    \centering
    \includegraphics[width=\linewidth]{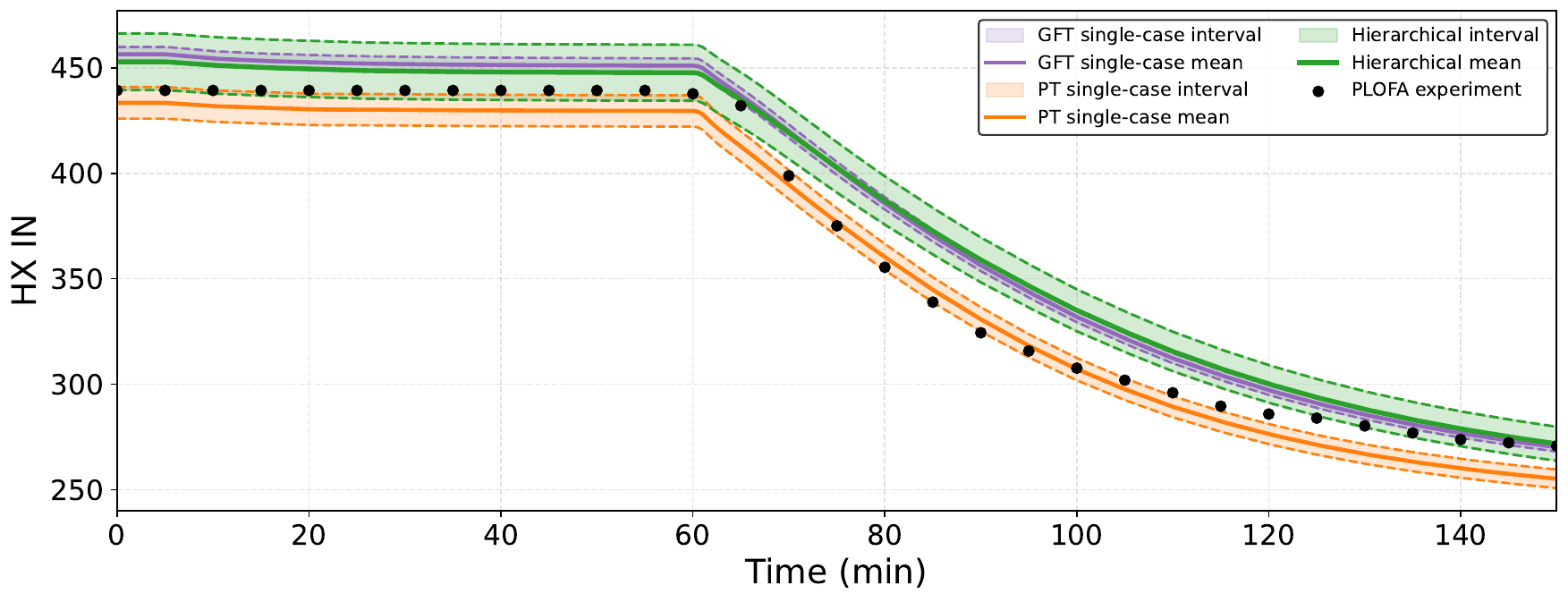}
    \caption{HX inlet temperature}
    \label{fig:plofa_hx_in}
\end{subfigure}

\caption{Validation of the GFT single-case, PT single-case, and hierarchical IUQ posterior predictions for the PLOFA transient.}
\label{fig:plofa_validation}
\end{figure}
{
{
Figure~\ref{fig:plofa_validation} compares the PLOFA predictions from the three calibration schemes with the measurements. Gas-lift removal and heater-power reduction begin at approximately 60 min. The flow adjusts rapidly, followed by a slower thermal response.
\par}
\par}

{
{
{Before the transient, PT-only calibration overpredicts mass flow, while the GFT-only and hierarchical means lie closer to the measurements. The closer GFT prediction is consistent with the information supplied by a calibration experiment that directly changes the circulation driving force. PT instead changes heater power at fixed gas injection, so its inferred hydraulic correction is constrained through a different coupled response. After gas-lift removal, all three predictions reproduce the sharp flow reduction and the subsequent low-flow regime. The clearest distinction in this channel is thus the initial circulation level, rather than whether the flow transition is captured.}
\par}
\par}

{
{
{The temperature comparisons show that closer agreement in mass flow does not ensure closer agreement in every thermal response. For FPS OUT and HX IN, PT-only calibration follows the measured temperature levels and cooling trends more closely over parts of the transient. This is consistent with the power-reduction experiment supplying information about the response to a changing heat source, including the effects of thermal storage and heat removal. GFT-only calibration gives a closer initial mass flow but larger deviations in some temperature channels. Taken together, these results show that the two experiments constrain different aspects of the coupled response, and that neither single-case calibration transfers equally well to all PLOFA outputs.}
\par}
\par}

{
{
{The hierarchical prediction retains a close initial mass-flow estimate and reproduces the principal temperature trends. Its temperature means lie between the single-case curves in several channels, reflecting the response obtained with the jointly inferred corrections. Differences from the measurements remain during parts of the HX outlet cooling response. Joint calibration therefore reconciles the two calibration datasets through one shared set of physical corrections, but this constraint does not ensure the smallest prediction error at every location. The remaining HX outlet discrepancy is relevant because the exchanger outlet temperature influences the coolant returning toward the heated section.}
\par}
\par}

{
{
{The hierarchical bands are wider in several temperature channels. Unlike direct propagation of a single-case power bias, the hierarchical prediction draws a new bias and residual scale from the population distributions inferred from GFT and PT. The prediction therefore includes uncertainty about how the new experiment may differ from the calibration cases, in addition to uncertainty in the shared corrections. This construction provides a mechanism for the larger spread, although the plotted bands do not separate the contributions of its individual sources. A wider interval is not by itself evidence of better uncertainty quantification; its value depends on coverage of the measurements together with the interval width. Proper scoring rules provide a basis for evaluating predictive distributions and intervals~\cite{gneiting2007scoring}; applying them would extend the visual comparison reported here.}
\par}
\par}

{
{
{The PLOFA comparison exposes the consequence of transferring corrections inferred from a single transient: a calibration that describes circulation well can still miss aspects of the thermal response, and conversely. The hierarchical model combines the two experiments while allowing the power bias and residual scale to vary for the new case. Its assessment consequently rests on both the accuracy of the coupled flow--temperature predictions and the uncertainty assigned to them, rather than on the location of one mean curve.}
\par}
\par}

\section{Conclusions}

{
{
A Flownex SE model of NACIE-UP was calibrated using GFT and PT, with shared resistance, thermal-capacitance, and conductivity corrections and hierarchical case-level power biases and residual scales. Adaptive PCA--GPR surrogates supported the inference, and the PLOFA experiment was excluded from calibration and used to assess prediction.
\par}

{
{The inferred corrections depended on the calibration transient. GFT and PT imposed different changes in circulation driving force and heater input, and their separate calibrations yielded different parameter distributions. Requiring common physical corrections shifted the joint estimates and separated the case-level power biases. The thermal-capacitance posterior lay above both single-case centers, showing that the joint fit selected a different combination of corrections rather than an average of the separate fits. These changes illustrate how constraints shared across experiments alter the allocation of mismatch between physical corrections and case-specific inputs.}
\par}

{
{PLOFA brought the hydraulic and thermal changes together in a transient excluded from calibration. GFT-only calibration gave a closer initial mass-flow prediction, whereas PT-only calibration followed parts of the temperature response more closely. The hierarchical model reproduced the main coupled trends using the shared corrections and new case-level draws. Its mean response was not the closest in every channel, and discrepancies remained in the HX outlet cooling response. The comparison therefore supports evaluating calibration transfer across both flow and temperature, rather than assuming that agreement in one output establishes predictive accuracy throughout the loop.}
\par}

{
{The surrogate comparisons supported response approximation at the tested inputs, enabling the calibration schemes to be examined through repeated posterior propagation. The engineering contribution is the assessment of how experimental choice and parameter sharing affect prediction of a combined flow--power transient. The hierarchical structure also provides a way to propagate case-to-case variability, but the wider predictive bands alone do not establish an improvement in uncertainty calibration.}
\par}

{
Two calibration experiments provide limited information about population variability. Additional transients and sensitivity checks on the population priors would test the inferred case-to-case spread. Quantitative predictive scores and surrogate checks across all propagated parameter regions would strengthen the PLOFA comparison. A non-hierarchical joint-calibration baseline would help distinguish the benefit of the hierarchical structure from the effect of adding a second dataset.
\par}
\par}

\section*{CRediT authorship contribution statement}
Zikang Yao: Writing – original draft, Formal analysis, Methodology, Investigation, Visualization, Data curation.  
Eugene Yee: Supervision, Conceptualization, Writing – review \& editing, Resources, Validation.  
Fue-Sang Lien: Funding acquisition, Project administration, Supervision, Writing – review \& editing.

\section*{Declaration of competing interest}
The authors declare that they have no known competing financial interests or personal relationships that could have appeared to influence the work reported in this paper.

\section*{Acknowledgments}
We acknowledge the support of the Natural Sciences and Engineering Research Council of Canada (NSERC) and Canadian Nuclear Safety Commission (CNSC), [funding reference number ALLRP 580447-2022].

\section*{Data availability}
The authors do not have permission to share data.

\bibliographystyle{elsarticle-num}   %

\bibliography{references2} 

\end{document}